\documentclass[pdflatex,sn-mathphys-num]{sn-jnl}

\usepackage{graphicx}%
\usepackage{epstopdf}
\usepackage{multirow}%
\usepackage{amsmath,amssymb,amsfonts}%
\usepackage{amsthm}%
\usepackage{mathrsfs}%
\DeclareFontFamily{U}{rsfs}{\skewchar\font127 }
\DeclareFontShape{U}{rsfs}{m}{n}{<-> rsfs10}{}
\usepackage[title]{appendix}%
\usepackage{xcolor}%
\usepackage{textcomp}%
\usepackage{verbatim}
\usepackage{manyfoot}%
\usepackage{booktabs}%
\usepackage{algorithm}%
\usepackage{algorithmicx}%
\usepackage{algpseudocode}%
\usepackage{listings}%

\theoremstyle{thmstyleone}%
\theoremstyle{thmstyletwo}%

\theoremstyle{thmstylethree}%

\usepackage[acronym,nopostdot]{glossaries}
\makeglossaries

\usepackage{siunitx}
\DeclareSIUnit\lumiunit{\per\square\centi\metre\per\second}

\begin{document}

\title[Detector-Agnostic Track Reconstruction at FCC-ee]{Detector-Agnostic Track Reconstruction at FCC-ee}

\author*[1,2,3]{\fnm{Andrea} \sur{De Vita}}\email{andrea.de.vita@cern.ch}

\author[2,3]{\fnm{Patrizia} \sur{Azzi}}

\author[1]{\fnm{Brieuc} \sur{François}}

\affil[1]{\orgname{CERN}, \orgaddress{\city{Geneva}, \country{Switzerland}}}

\affil[2]{\orgname{INFN Sezione di Padova}, \orgaddress{\city{Padova}, \country{Italy}}}

\affil[3]{\orgdiv{Dipartimento di Fisica e Astronomia}, \orgname{University of Padova},
\orgaddress{\city{Padova}, \country{Italy}}}

\newacronym{fcc}{FCC}{Future Circular Collider}
\newacronym{gatr}{GATr}{Geometric Algebra Transformer}
\newacronym{daf}{DAF}{Deterministic Annealing Filter}
\newacronym{qcd}{QCD}{Quantum Chromodynamics}
\newacronym{ml}{ML}{Machine Learning}
\newacronym{cepc}{CEPC}{Circular Electron Positron Collider}
\newacronym{tpc}{TPC}{Time Projection Chamber}
\newacronym{maps}{MAPS}{monolithic active pixel sensor}
\newacronym{ggtf}{GGTF}{Geometric Graph Track Finder}
\newacronym{clic}{CLIC}{ Compact Linear Collider}
\newacronym{agora}{AGORA}{Advanced Glass Optimized Research Apparatus}
\newacronym{alfa}{ALFA}{Advanced Lightweight and Fine-grained Apparatus}
\newacronym{allegro}{ALLEGRO}{A Lepton-Lepton collider Experiment with Granular Read-Out}
\newacronym{ild}{ILD}{International Large Detector}
\newacronym{cld}{CLD}{CLIC-like detector}
\newacronym{idea}{IDEA}{Innovative Detector for e+e- Accelerator}
\newacronym{poca}{POCA}{point of closest approach}
\newacronym{ilc}{ILC}{International Linear Collider}
\newacronym{mlp}{MLP}{Multilayer Perceptron}
\newacronym{gnn}{GNN}{Graph Neural Network}

\abstract{Several FCC-ee detector concepts employ gaseous tracking systems, where a low material budget and a large number of measurements enable high-precision tracking, but wire-based measurements introduce a left--right ambiguity. We present a detector-agnostic track reconstruction chain, implemented as Gaudi algorithms within Key4hep, designed to operate across different tracking technologies, including wire-based detectors. Track finding is performed with \gls{ggtf}, which represents hits as projective geometric algebra multivectors and groups them using a \gls{gatr} network trained with object condensation and deployed through ONNX Runtime. The resulting track candidates are subsequently fitted with GENFIT2, whose \gls{daf} resolves left--right ambiguities in wire measurements and rejects outliers. The reconstruction chain is evaluated using $\mathrm{Z}\to\mathrm{q\bar{q}}$ ($\mathrm{q}=\mathrm{u,d,s}$) events at $\sqrt{s}=\SI{91}{\GeV}$ in the IDEA detector concept, featuring a drift chamber as its main tracking system. The tracking efficiency exceeds 95\% above \SI{0.1}{\GeV} and reaches 99\% above \SI{0.7}{\GeV}, with a per-mille-level fake rate above \SI{0.2}{\GeV}. The fitted tracks achieve a relative $p_\mathrm{T}$ resolution of $7\times10^{-4}$ and impact-parameter resolutions of approximately \SI{3}{\micro\metre} at high momentum. CPU processing takes 0.2--\SI{5}{\second} per event for track finding, while the fitting time is dominated by looping tracks.}

\keywords{Future Circular Collider, Drift chamber, Track reconstruction, Machine learning, Geometric Algebra Transformer, GENFIT2, Deterministic Annealing Filter, Key4hep}

\maketitle

\section{Introduction}
\label{sec:intro}

The \gls{fcc} programme envisages a high-luminosity electron--positron collider, \gls{fcc}-ee, as its first stage. Located in a tunnel of approximately \SI{90.7}{\kilo\metre} circumference in the Geneva area, it is expected to produce large samples of Z bosons, W pairs, Higgs bosons and top-quark pairs~\cite{FCC_FSR_Vol1,FCC_FSR_Vol2}. Exploiting these data for precision measurements requires stringent control of systematic uncertainties and, consequently, highly efficient and robust charged-particle reconstruction.

Several \gls{fcc}-ee detector concepts employ gaseous tracking detectors, such as drift chambers and straw-tube trackers. Their low material budget and large number of measurements make them attractive for precision tracking, but their one-dimensional measurements introduce a left--right ambiguity that must be resolved during reconstruction. The variety of detector concepts also motivates algorithms that are independent of a specific detector geometry and can be reused across different configurations.

This work presents a detector-agnostic track reconstruction chain developed within the Key4hep software framework. Track finding is performed with a machine-learning approach based on the \gls{gatr} architecture~\cite{GATr}, while track fitting uses GENFIT2 and its \gls{daf} to handle competing wire measurements~\cite{GENFIT2_Bilka,DAF_Fruhwirth}. The chain is evaluated using the IDEA drift chamber, with emphasis on reconstruction performance and the treatment of wire-hit ambiguities. Its applicability beyond gaseous tracking systems is further investigated through a comparison with the silicon-based tracker of CLD, another detector concept developed for \gls{fcc}-ee.

The paper is organized as follows. Section~\ref{sec:fccee} summarizes the \gls{fcc}-ee detector concepts and their tracking systems, while Sec.~\ref{sec:key4hep} introduces the common software framework. Section~\ref{sec:tracking_reconstruction} describes the reconstruction chain, including \gls{ggtf} track finding and GENFIT2 track fitting. The performance is presented and discussed in Secs.~\ref{sec:results}, followed by the conclusions in Sec.~\ref{sec:conclusions}.

\section{FCC-ee Tracking Systems}
\label{sec:fccee}
Six detector concepts are currently under study: AGORA, ALFA, ALLEGRO, CLD, IDEA and ILD. They explore different combinations of silicon and gaseous tracking technologies, as summarized in Table~\ref{tab:concepts}.

The different approaches reflect the trade-off between spatial resolution and material budget. Silicon trackers provide excellent spatial precision, while gaseous detectors offer low material budget and large tracking volumes. In particular, the IDEA drift chamber provides up to 112 measurements per track, while its silicon wrapper adds precise, time-resolved measurements that complement the drift chamber for particle identification~\cite{IDEA_2025,FCC_FSR_Vol1}.

\begin{table}[htbp]
\centering
\vspace{-15pt}
\caption{Main tracking technologies of the \gls{fcc}-ee detector concepts.}
\label{tab:concepts}
\small
\begin{tabular}{@{}llll@{}}
\toprule
Concept & Vertex detector & Main tracker & Outer tracker / wrapper \\
\midrule
AGORA   & Curved MAPS & Si + TPC & -- \\
ALFA    & Curved MAPS & MAPS & MAPS \\
ALLEGRO & MAPS / curved MAPS & Drift chamber & Si wrapper\\
CLD     & Curved MAPS & Si inner + outer trackers & -- \\
IDEA    & MAPS & Drift chamber & Si wrapper \\
ILD     & Silicon pixels & Si inner tracker + TPC & -- \\
\bottomrule
\vspace{-30pt}
\end{tabular}
\end{table}

\section{Common Software: Key4hep}
\label{sec:key4hep}

\gls{fcc}-ee detector concepts share the Key4hep software stack, also adopted by the linear-collider and \gls{cepc} communities~\cite{Key4hep}. Event processing is managed by Gaudi, which organizes reconstruction into algorithms configured through Python steering files~\cite{Gaudi}.

The EDM4hep data model provides a common representation of simulated hits, digitized measurements and reconstructed objects~\cite{EDM4hep,PODIO}. Detector geometry and material properties are described by DD4hep, which also provides access to the magnetic field~\cite{DD4hep}. These interfaces allow reconstruction algorithms to operate on common event data while accessing detector information without relying on concept-specific implementations. Both the track finder and fitter presented here are implemented as Gaudi algorithms using EDM4hep and DD4hep.

\section{Tracking Reconstruction Chain}
\label{sec:tracking_reconstruction}

\begin{figure}[htbp]
\centering
\includegraphics[width=1\linewidth]{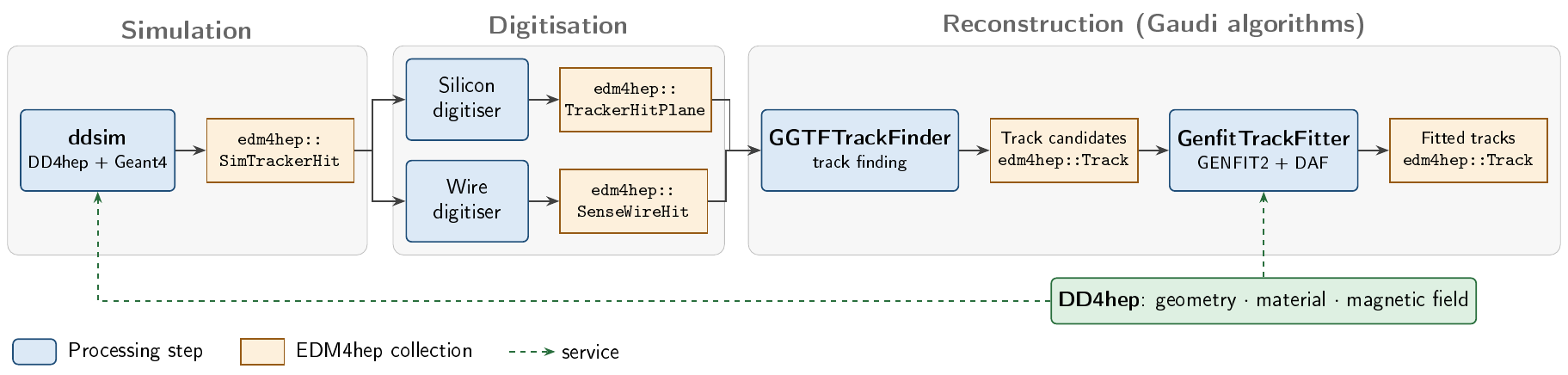}
\caption{Overview of the tracking reconstruction chain, from digitised EDM4hep hits to \gls{ggtf} track candidates and GENFIT2 fitted tracks.}
\label{fig:reco_chain}
\end{figure}

The reconstruction chain comprises two stages: track finding and track fitting. As shown in Fig.~\ref{fig:reco_chain}, the \gls{ggtf} algorithm groups detector hits into track candidates, which are subsequently fitted with GENFIT2 using the \gls{daf} to estimate their parameters and covariance matrices. Both stages are implemented as Gaudi algorithms and exchange data through EDM4hep collections. The IDEA detector is used as a reference to demonstrate reconstruction in a system whose main tracking component is a drift chamber.

Events are simulated with \texttt{ddsim}, the DD4hep interface to Geant4. The resulting \texttt{edm4hep::SimTrackerHit} collections are processed by dedicated digitizers: silicon hits are converted into \texttt{edm4hep::TrackerHitPlane} objects, while wire hits are combined into \texttt{edm4hep::SenseWireHit} objects.

The reconstruction algorithms operate on these EDM4hep collections, while DD4hep provides the detector geometry, material and magnetic field. The \texttt{GGTFTrackFinder} algorithm produces track candidates, which are passed to \texttt{GenfitTrackFitter} to obtain fitted tracks and associated states.

\subsection{Track Finding With GGTF}
\label{sec:finding}

Track finding uses the \gls{ggtf} method, which combines geometric algebra, the \gls{gatr} neural-network architecture and object condensation~\cite{GGTF_CHEP2024, GATr, ObjectCondensation}. The network processes all hits in an event simultaneously and groups them into track candidates without requiring a predefined number of tracks or an analytical model of the particle trajectories.

\subsubsection{Input Representation And Model Architecture}
\label{subsec:architecture}

An event is represented by the set of hits $X=\{X_\mathrm{VTX},X_\mathrm{DCH},X_\mathrm{SiW},\dots\}$ recorded by the tracking sub-detectors. The network maps each hit to a point $\mathbf{x}_i$ in a learned embedding space and assigns it a condensation score $\beta_i$. Hits from the same particle are expected to form a cluster, while noise hits remain unassigned. This approach accommodates prompt, displaced and kinked tracks, as well as loopers, without imposing a specific trajectory model.

The inputs are read from the digitised EDM4hep collections: planar silicon hits (\texttt{edm4hep::TrackerHitPlane}) and wire hits (\texttt{edm4hep::SenseWireHit}). Each hit is encoded as a multivector of the projective geometric algebra $\mathbb{G}_{3,0,1}$~\cite{GATr}:
\begin{equation}
 M_i =
 \mathcal{E}_\mathrm{point}(\mathbf{p}_i)
 +\mathcal{E}_\mathrm{scalar}(h_i)
 +\mathcal{E}_\mathrm{transl}(\mathbf{v}_i),
 \label{eq:hit_embedding}
\end{equation}
where $\mathbf{p}_i$ is the reference position, $h_i$ identifies the hit type and $\mathbf{v}_i$ encodes a displacement. For silicon hits, $\mathbf{p}_i$ is the measured position and $\mathbf{v}_i=0$. For wire hits, $\mathbf{p}_i$ is the left position of the two possible drift positions and $\mathbf{v}_i$ connects them, retaining the left--right ambiguity in the network input.

Two output heads predict the embedding coordinates $\mathbf{x}_i\in\mathbb{R}^{D}$, with configurable dimension $D$, and the condensation score $\beta_i\in[0,1]$.

\subsubsection{Loss Function And Clustering}
\label{subsec:loss}

The network is trained using a variant of the object condensation loss~\cite{ObjectCondensation}. Hits associated with the same simulated particle form an object $k$, while unassociated hits are treated as noise. Each hit is assigned a charge
\begin{equation}
 q_i=\operatorname{arctanh}^2(\beta_i)+q_\mathrm{min},
 \label{eq:oc_charge}
\end{equation}
where $\beta_i$ is clipped below one for numerical stability. The hit with the largest charge in each object is its condensation point, denoted by $\alpha_k$.

The loss combines attractive and repulsive potentials, respectively pulling hits towards their object condensation point and separating different objects:
\begin{align}
 \mathcal{L}_\mathrm{att}
 &=\frac{1}{K}\sum_{k=1}^{K}\frac{1}{N_k}
 \sum_{i\in k}q_iq_{\alpha_k}
 \ln\left(1+\frac{e}{2}d_{ik}^{2}\right),\\
 \mathcal{L}_\mathrm{rep}
 &=\frac{1}{K}\sum_{k=1}^{K}
 \frac{1}{|\bar{k}|}\sum_{i\in\bar{k}}
 q_iq_{\alpha_k}V_\mathrm{rep}(d_{ik}),
 \label{eq:oc_potentials}
\end{align}
where $d_{ik}=\|\mathbf{x}_i-\mathbf{x}_{\alpha_k}\|$, $N_k$ is the number of hits in object $k$, $K$ is the number of objects and $\bar{k}$ denotes the other hits in the event. The attractive potential reduces the contribution of distant outliers, while two repulsive options are implemented: a Gaussian, $V_\mathrm{rep}(d)=\exp(-d^2/2)$, and a compact hinge, $V_\mathrm{rep}(d)=\max(0,1-d)$.

Additional terms encourage high condensation scores at object seeds, suppress scores on noise hits and discourage multiple seeds within an object. A variance regularizer, $\mathcal{L}_\mathrm{var}$, reduces the spread of hits around their object centroid. The total loss is
\begin{equation}
\begin{split}
 \mathcal{L}={}&
 w_\mathrm{att}\mathcal{L}_\mathrm{att}
 +w_\mathrm{rep}\mathcal{L}_\mathrm{rep}
 +\mathcal{L}_{\beta,\mathrm{sig}}
 +\mathcal{L}_{\beta,\mathrm{noise}}\\
 &+w_\mathrm{supp}\mathcal{L}_{\beta,\mathrm{supp}}
 +w_\mathrm{var}\mathcal{L}_\mathrm{var}.
\end{split}
\label{eq:oc_total}
\end{equation}
The relative contributions are controlled by weights, with the variance term increased progressively during training.

At inference, candidates are formed through greedy clustering in the embedding space. Hits with $\beta_i>t_\beta$ are selected as seeds in decreasing score order, and each seed collects remaining hits within a distance $t_d$. Clusters with fewer than $n_\mathrm{min}$ hits are discarded. The parameters $t_\beta$, $t_d$ and $n_\mathrm{min}$ control the balance between merging nearby tracks and splitting individual tracks.

The embeddings can be computed once on the validation sample and reused to optimise the clustering thresholds. Their performance is evaluated through the tracking efficiency $\varepsilon$ and fake rate $f$, using one-to-one matching between reconstructed candidates and simulated particles.

\subsubsection{Training And Deployment In Key4hep}
\label{subsec:training_deployment}

The models are trained on fully simulated and digitized $\mathrm{e^+e^-}\to\mathrm{Z}\to\mathrm{q\bar{q}}$ ($\mathrm{q}=\mathrm{u,d,s}$) events at $\sqrt{s}=\SI{91}{\GeV}$, using the \texttt{IDEA\_o1\_v04} geometry. The dataset contains 300,000 training and 50,000 validation events. Simulated particles with at least three associated hits are used as targets, including secondary particles and loopers; unassociated hits form the noise class.

The trained network is exported from PyTorch to ONNX and deployed in a Gaudi algorithm using ONNX Runtime. 

\subsection{Track Fitting With GENFIT2 And The DAF}
\label{sec:fitting}

The track candidates produced by \gls{ggtf} contain hit references but no track parameters. The fitting stage estimates the trajectory and its covariance matrix, accounting for the magnetic field and detector material. For wire measurements, it also resolves the left--right ambiguity and rejects incompatible hits. The fitting is based on GENFIT2~\cite{GENFIT2_Bilka}.

\subsubsection{GENFIT2 And The Deterministic Annealing Filter}
\label{subsec:genfit_daf}

GENFIT2 is an experiment-independent track-fitting framework based on Kalman filtering~\cite{GENFIT2_Bilka}. It separates detector measurements, track representations and fitting algorithms. In this work, the \texttt{RKTrackRep} representation uses Runge--Kutta integration to propagate tracks through the magnetic field and detector material.

A GENFIT2 track consists of an ordered sequence of \texttt{TrackPoint} objects, each of which can contain competing measurements. Silicon hits are represented by \texttt{PlanarMeasurement} objects defined on the sensor plane. Wire hits are represented by \texttt{WirePointMeasurement} objects. Since a wire provides a drift distance but not the side on which the particle passed, two mirror measurements at $\pm r_\mathrm{drift}$ are associated with the same track point. These are represented using a virtual plane containing the wire~\cite{GENFIT2_Bilka}.

The \gls{daf} handles the ambiguity by assigning weights to competing measurements and iteratively updating them according to their residuals~\cite{DAF_Fruhwirth}. A temperature parameter is progressively reduced: at high temperature, competing measurements have similar weights, while at lower temperature the weights converge towards zero or one depeding on the compatibility of the measurement with the fitted trajectory. A cutoff also suppresses measurements inconsistent with the track, allowing outliers to be rejected.

\subsubsection{Implementation In Key4hep}
\label{subsec:fit_implementation}

The fitter is implemented as a Gaudi algorithm that reads track candidates and their EDM4hep hits and writes the fitted tracks. GENFIT2 accesses detector information through the abstract interfaces \texttt{genfit::AbsMaterialInterface} and \texttt{genfit::AbsBField}, which are adapted to DD4hep by dedicated classes.

The \texttt{GenfitMaterialInterface} navigates the DD4hep geometry, represented by a ROOT \texttt{TGeoManager}, to provide the material properties and distance to the next volume boundary required for energy-loss and multiple-scattering calculations. The \texttt{GenfitField} class queries the DD4hep magnetic-field map.

The \texttt{GenfitTrack} class converts EDM4hep hits into GENFIT2 measurements. It builds \texttt{PlanarMeasurement} objects from \texttt{edm4hep::TrackerHitPlane} hits and \texttt{WirePointMeasurement} objects from \texttt{edm4hep::SenseWireHit} hits, retrieving the wire geometry from DD4hep. After fitting, the track parameters and covariance matrices are converted to the EDM4hep helix parametrisation $(d_0,\phi,\omega,z_0,\tan\lambda)$ using the corresponding Jacobian. The output also includes the fit $\chi^2$, number of degrees of freedom and associated hits.

\subsubsection{Track Seeding}
\label{subsec:seeding}

The \gls{daf} requires an initial track state and covariance matrix. Since \gls{ggtf} returns an unordered set of hits, these must first be ordered along the trajectory. Hits are initially sorted by their distance from a reference point, normally the interaction point. For loopers, this ordering is valid only up to the first turning point, so the seed is estimated from the first arc.

Two strategies are implemented to identify this arc. The default method orders hits along $z$ and identifies the first maximum of the unwrapped local azimuthal angle $\phi_\mathrm{local}$ around the fitted circle centre. A fallback method selects the longest monotonic-$\phi_\mathrm{local}$ sequence, which is more suitable for tracks travelling almost perpendicular to the magnetic field, where successive turns can overlap in $z$.

In a solenoidal field, the transverse trajectory is circular. A circle fit to the selected hit positions determines the centre and radius $R_c$, giving the transverse momentum estimate
\begin{equation}
 p_\mathrm{T}\,[\si{\GeV}]
 =0.3\,|B_z|\,[\si{\tesla}]R_c\,[\si{\metre}].
\end{equation}
The point on the circle closest to the reference point defines the transverse seed position, while the tangent gives the momentum direction. The charge sign follows from the sense of rotation and the magnetic-field direction.

The longitudinal component is estimated from a linear fit $z=aR+b$, with
\begin{equation}
 R_i=\sqrt{(x_i-x_\mathrm{ref})^2+(y_i-y_\mathrm{ref})^2}.
\end{equation}
The intercept gives the longitudinal position at the point of closest approach, $z_\mathrm{PCA}=b$, and the slope provides $\tan\lambda\simeq a$, with $p_z=a\,p_\mathrm{T}$. If the transverse radii are nearly identical, the fit is ill-conditioned; in this case, the slope is set to zero and the mean hit $z$ coordinate is used.

The resulting Cartesian position and momentum are passed to GENFIT2. If the circle fit is unstable, a fallback seed is constructed from the mean hit position and a \SI{1}{\GeV} momentum directed along the first-to-last hit direction. The initial covariance is chosen with large uncertainties in the helix parameters $(d_0,\phi_0,\omega,z_0,\tan\lambda)$ and transformed to the Cartesian basis required by GENFIT2.

\section{Results}
\label{sec:results}

The performance of the proposed reconstruction chain is evaluated using simulated events in the IDEA detector, and its portability is then demonstrated on the CLD detector. The evaluation addresses both the ability of \gls{ggtf} to identify particle trajectories from detector hits and the accuracy of the fitted track parameters obtained with GENFIT2. Track-finding performance is assessed in terms of reconstruction efficiency and fake rate, while track fitting is evaluated through residuals, pulls, parameter resolutions and fit quality. The dependence of these quantities on relevant kinematic and detector variables is investigated, together with the computational cost of the reconstruction. Finally, the same reconstruction steps are applied to CLD, whose all-silicon tracker differs substantially from the IDEA layout combining a drift chamber with silicon vertex and wrapper layers. This shows that the approach is not tied to a specific detector geometry or tracking technology.

\subsection{Performance Metrics}
\label{subsec:metrics}

Track-finding performance is assessed by matching reconstructed track candidates to simulated particles based on their associated hits. The \textit{double-majority criterion} is adopted: a reconstructed candidate is matched to a simulated particle if more than 50\% of the candidate's hits originate from that particle and, simultaneously, more than 50\% of the particle's hits are associated with the candidate. Matching is performed on a one-to-one basis, ensuring that each reconstructed candidate and simulated particle contributes to at most one match. This prevents duplicate candidates associated with the same simulated particle from being counted as successfully reconstructed tracks.

The tracking efficiency, $\varepsilon$, measures the fraction of reconstructable simulated particles successfully matched to a reconstructed candidate, while the fake rate, $f$, quantifies the fraction of reconstructed candidates that are not matched to any simulated particle.

The resolutions of the transverse momentum, $p_\mathrm{T}$, and the impact parameters, $d_0$ and $z_0$, are studied as a function of track kinematics. They are extracted from the corresponding residual distributions using double-Gaussian fits. The fit quality is further characterized by the $\chi^2$ per degree of freedom, $\chi^2/\mathrm{ndf}$.

Finally, computational performance is evaluated in terms of processing time per event. Timing is measured separately for GGTF inference, the subsequent clustering stage, and GENFIT2 fitting, allowing the computational cost of each component and of the overall reconstruction chain to be quantified.

\subsection{Track Finding Performance}\label{subsec:finding_perf}

The track-finding efficiency of \gls{ggtf} is evaluated on $Z/\gamma^{*}\to q\bar{q}$ ($q=u,d,s$) events at $\sqrt{s}=91$~GeV, simulated with the IDEA detector model (o1 v04). Unless stated otherwise, the results are obtained on 5000 events with clustering parameters $t_\beta=0.7$ and $t_d=0.1$. The reconstructable particles are those with $\text{genStatus}=1$ (stable generator-level particles), $10^{\circ}<\theta<170^{\circ}$ and $p_\mathrm{T}>0.1$~GeV, with at least two silicon hits ($N_\mathrm{SI}\geq 2$) and at least five drift-chamber hits ($N_\mathrm{CDC}\geq 5$). Efficiencies are computed with the one-to-one, double-majority hit-based matching described in Sec.~\ref{subsec:metrics}.

\begin{figure}[htbp]
    \centering
    \includegraphics[width=1\textwidth]{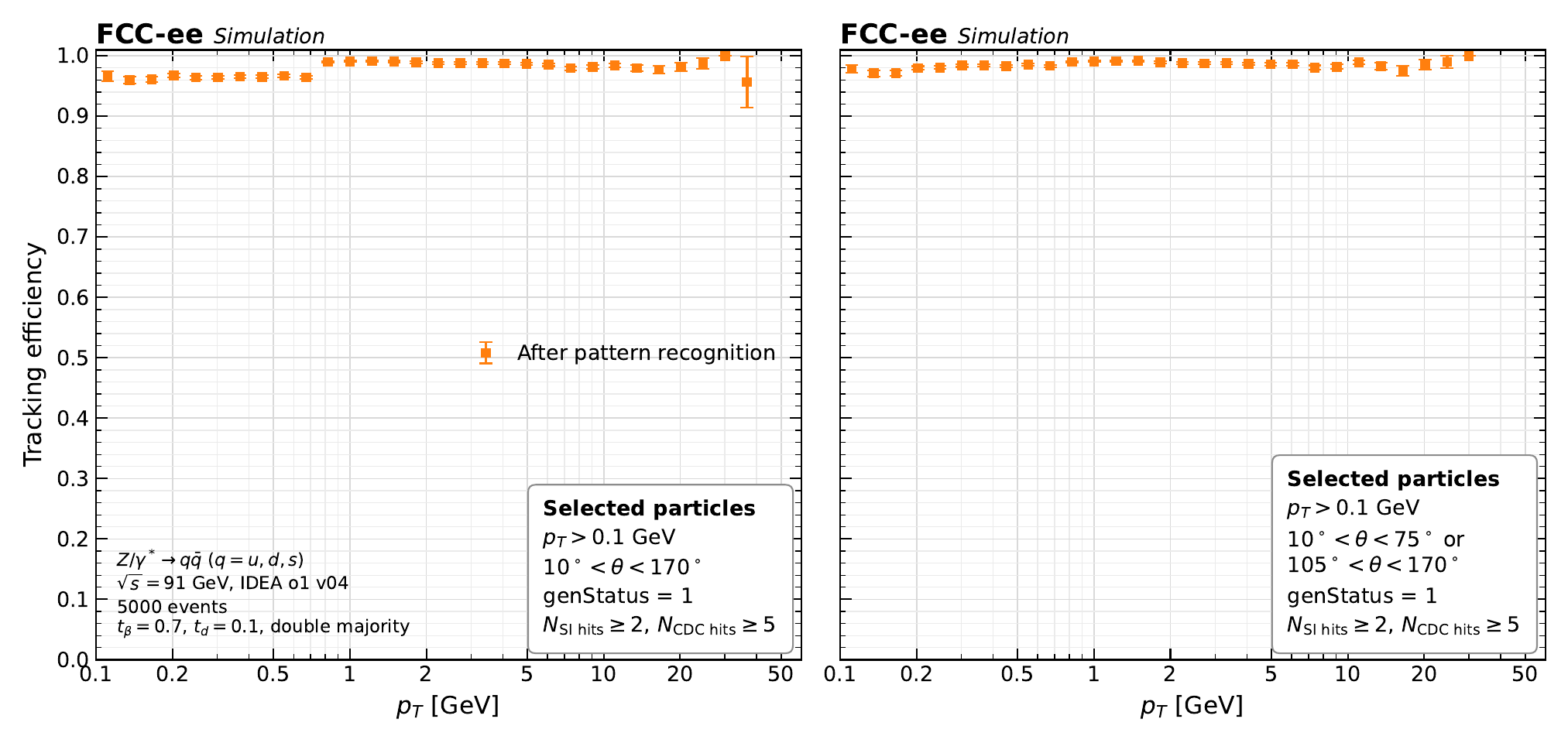}
    \includegraphics[width=0.68\textwidth]{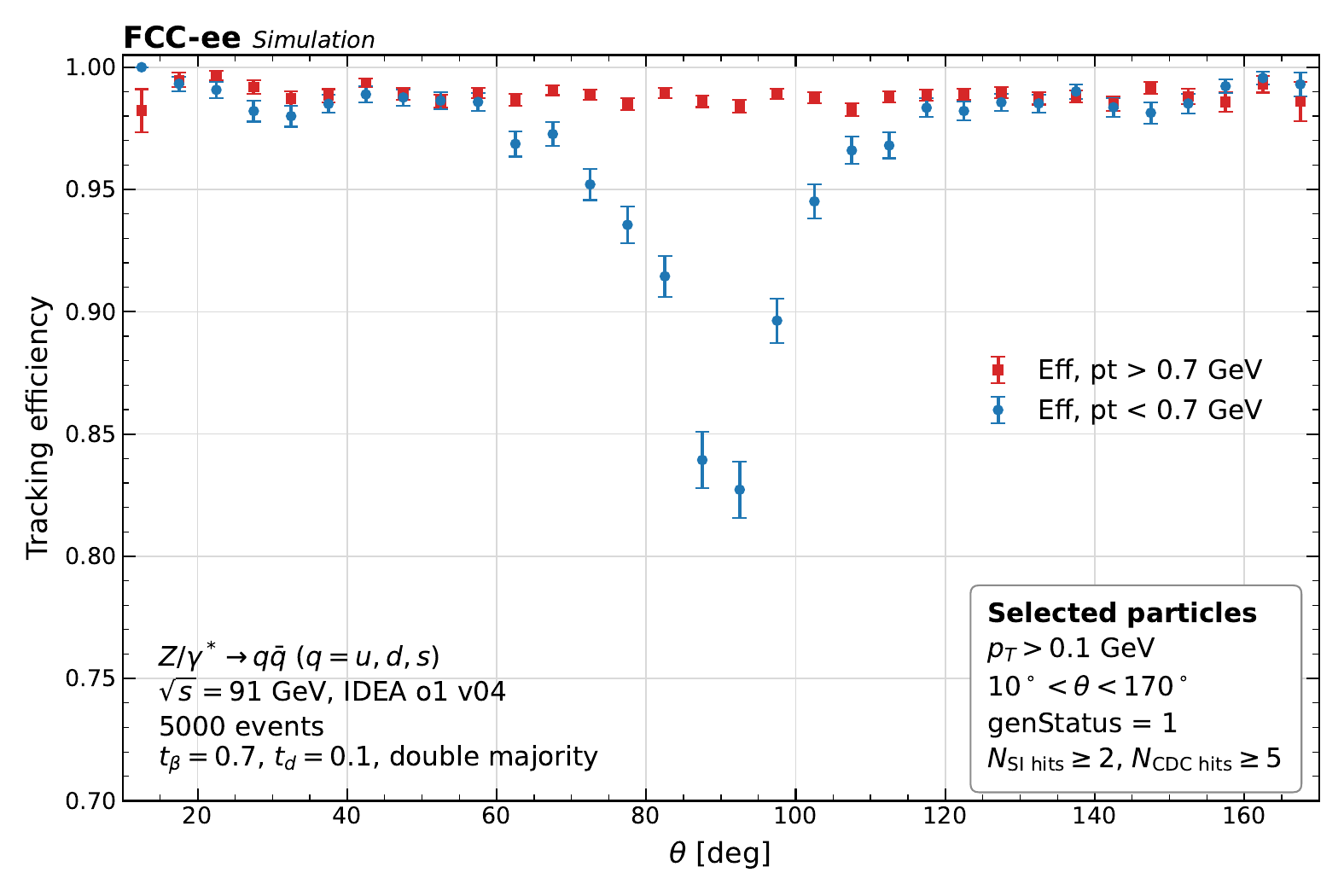}
    \caption{Tracking efficiency after pattern recognition as a function of (\textbf{top}) transverse momentum $p_\mathrm{T}$, over the full angular acceptance ($10^{\circ}<\theta<170^{\circ}$) and excluding the central region ($75^{\circ}<\theta<105^{\circ}$), and (\textbf{bottom}) polar angle $\theta$, shown separately for particles with $p_\mathrm{T}<0.7$~GeV and $p_\mathrm{T}>0.7$~GeV.}
    \label{fig:efficiency}
\end{figure}

\paragraph{Dependence on $p_\mathrm{T}$ and $\theta$.}
Figure~\ref{fig:efficiency} summarises the tracking efficiency as a function of transverse momentum and polar angle. The upper plot shows the efficiency versus $p_\mathrm{T}$ over the full angular acceptance and with the central region $75^{\circ}<\theta<105^{\circ}$ excluded. Over the full acceptance, the efficiency is about 96--97\% below $p_\mathrm{T}\simeq 0.7$~GeV, rising to $\sim$99\% above this value and remaining at 98--99\% up to the highest momenta, where statistical uncertainties become larger. Excluding the central region increases the low-$p_\mathrm{T}$ efficiency to 97--98\% and largely reduces the step around 0.7~GeV, while leaving the high-$p_\mathrm{T}$ plateau unchanged. This indicates that the inefficiency for soft tracks is concentrated in the central region.

The lower plot shows the efficiency as a function of $\theta$, separately for $p_\mathrm{T}<0.7$~GeV and $p_\mathrm{T}>0.7$~GeV. While the high-$p_\mathrm{T}$ efficiency remains approximately uniform across the angular acceptance at 98--100\%, the low-$p_\mathrm{T}$ efficiency is similar in the forward and backward regions but decreases between $\theta\approx 65^{\circ}$ and $\theta\approx 115^{\circ}$, reaching a minimum of $\sim$83\% around $\theta=90^{\circ}$. In the 2~T magnetic field, particles with $p_\mathrm{T}\lesssim 0.6$~GeV do not reach the outer wall of the drift chamber. At central angles, their small longitudinal momentum causes them to loop several times inside the chamber, producing overlapping hits that are more difficult to cluster, whereas at forward and backward angles they can escape through the endcaps. Overall, \gls{ggtf} reconstructs more than 95\% of reconstructable particles over almost three orders of magnitude in $p_\mathrm{T}$, with the main inefficiencies arising from low-momentum loopers at central angles.

\subsubsection{Fake Rate}\label{subsubsec:fake_rate}

\begin{figure}[htbp]
    \centering
    \includegraphics[
        width=0.65\textwidth
    ]{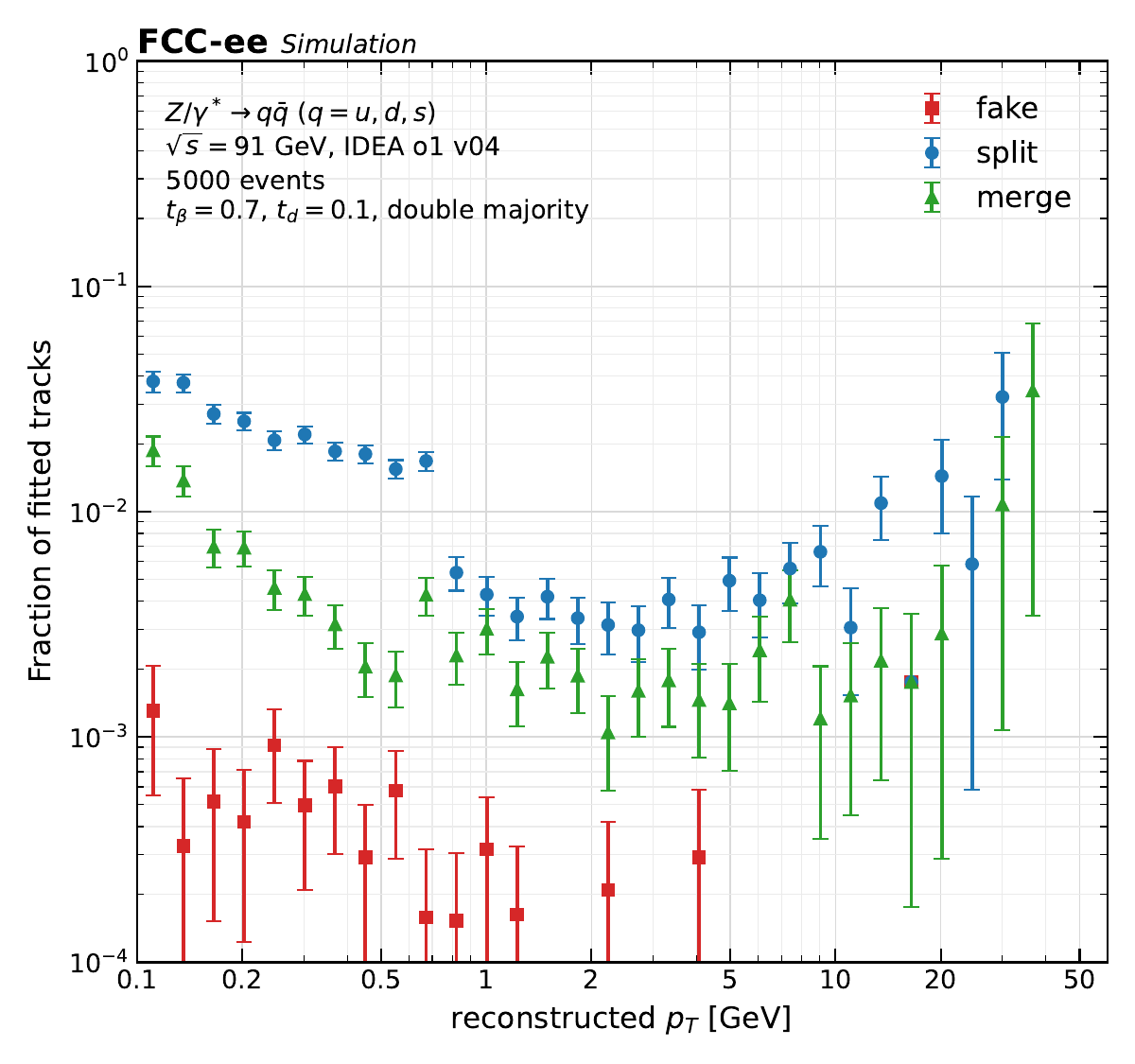}
    \caption{Fractions of fitted tracks classified as fake, split, and merged as a function of the reconstructed $p_\mathrm{T}$, for the full reconstruction chain (pruned \gls{ggtf} and GENFIT2 fit with the pion hypothesis). The results are obtained from 5000 $\mathrm{Z}/\gamma^*\to\mathrm{q\bar{q}}$ ($\mathrm{q}=\mathrm{u,d,s}$) events at $\sqrt{s}=91$~GeV in IDEA o1 v04, using $t_\beta=0.7$ and $t_d=0.1$ with the double-majority matching criterion.}
    \label{fig:fake_rate}
\end{figure}

Figure~\ref{fig:fake_rate} shows the fractions of fitted tracks classified as fake, split, or merged as a function of the reconstructed $p_\mathrm{T}$, using the full reconstruction chain. A fake track is characterized by both purity and efficiency below 0.5, while a split track has purity above 0.5 and efficiency below 0.5. Conversely, a merged track has purity below 0.5 and efficiency above 0.5.

Fake tracks represent the smallest contribution across the full momentum range, with fractions generally below $10^{-3}$ and no clear dependence on $p_\mathrm{T}$. Split tracks are the dominant source of misreconstruction, accounting for approximately 3--4\% at low momentum. Their fraction decreases to around 0.3--0.5\% in the intermediate momentum range before increasing again at higher momenta. Merged tracks exhibit a similar decreasing trend at low momentum, falling from approximately 2\% at $p_\mathrm{T}\approx 0.1$~GeV to around 0.1--0.3\% over the intermediate range. At high momentum, both split and merged fractions show larger fluctuations and statistical uncertainties, owing to the limited number of reconstructed tracks in these bins.

The larger fractions of split and merged tracks compared with fake tracks indicate that the residual reconstruction inefficiencies are primarily associated with the choice of track-to-particle association, so it does not indicate necessarily an inefficiency of the reconstruction. The increase in split and merged fractions at low momentum is consistent with the greater difficulty of reconstructing soft, strongly curved trajectories, including loopers.

\subsubsection{Computational Performance}\label{subsubsec:timing}

\begin{figure}[htbp]
    \centering
    \includegraphics[
        width=1\textwidth,
    ]{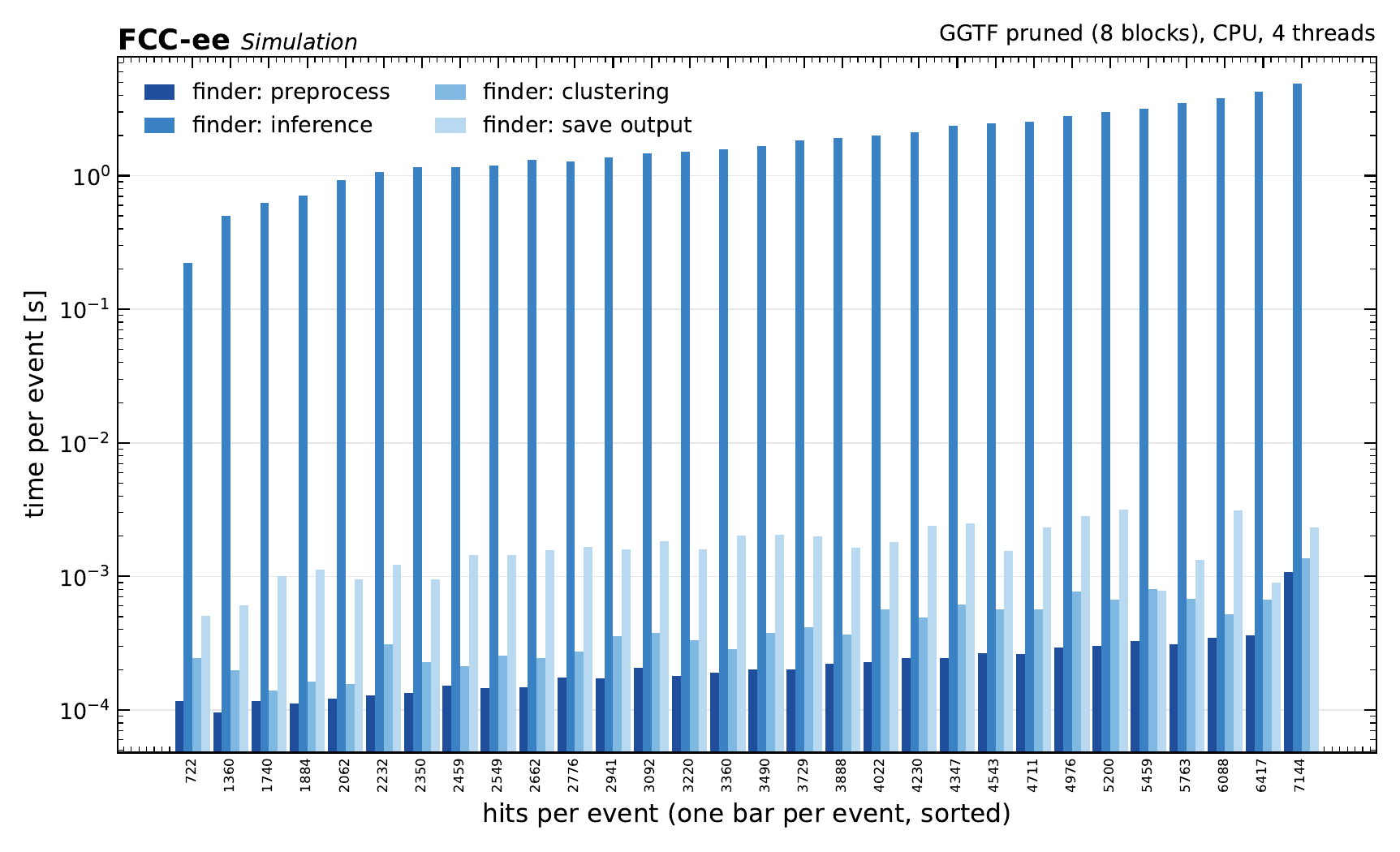}
    \caption{Time per event of each phase of the track finder (preprocessing, inference, clustering, output saving) for 30 $Z\to uds$ events sorted by the number of hits, for the pruned \gls{ggtf} model (8 blocks) on CPU with 4 threads. The vertical axis is logarithmic.}
    \label{fig:timing}
\end{figure}

Figure~\ref{fig:timing} shows the time per event for each phase of the track finder (preprocessing, \gls{gnn} inference, clustering and output saving), with events sorted by their number of hits. The measurements were performed on an x86\_64 machine equipped with an AMD EPYC 7302 processor, featuring a maximum clock frequency of 3.3~GHz. CPU inference was configured to use 4 threads. The test consists of 30 $Z\to uds$ events containing between $\sim$700 and $\sim$7100 hits, using the pruned \gls{ggtf} model with 8 blocks. Inference dominates the computational cost, taking $\sim$0.2~s for the smallest event ($\sim$700 hits) and increasing to $\sim$5~s for events with $\sim$7000 hits. All other phases take between $\sim 10^{-4}$ and $\sim 3\times10^{-3}$~s per event, more than two orders of magnitude less than inference. Consequently, the total track-finding time is effectively determined by the network inference, while clustering introduces negligible additional overhead.

\subsection{Track Fitting Performance}\label{subsec:fitting_perf}

The track candidates found by \gls{ggtf} are fitted with GENFIT2 using the \gls{daf} and the pion mass hypothesis. All results in this section are obtained on the same 5000-event sample used in Sec.~\ref{subsec:finding_perf}.

\subsubsection{Fit Performance}\label{subsubsec:fit_performance}

\begin{figure}[htbp]
    \centering
    \includegraphics[width=0.49\textwidth]{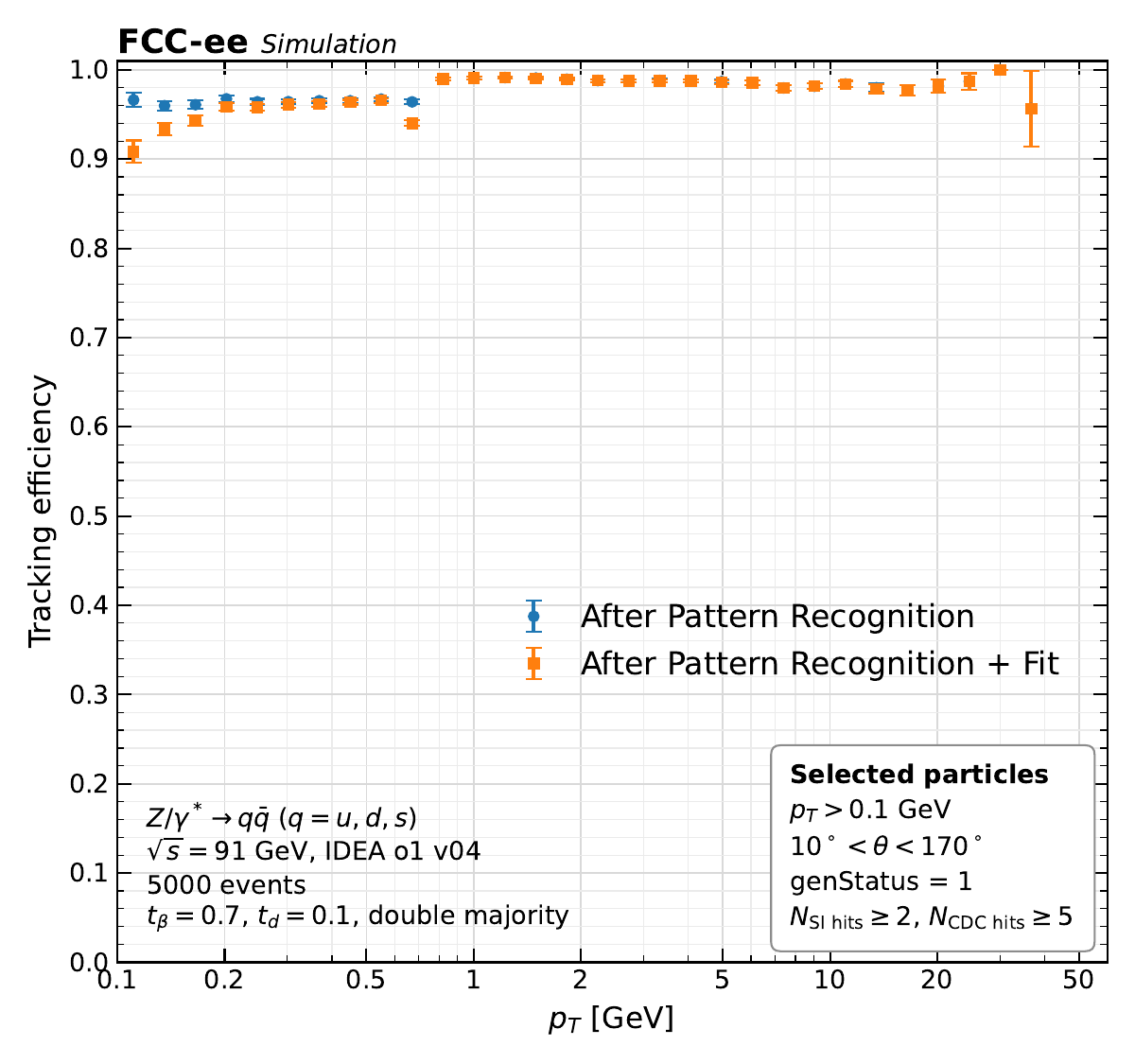}
    \hfill
    \includegraphics[width=0.49\textwidth]{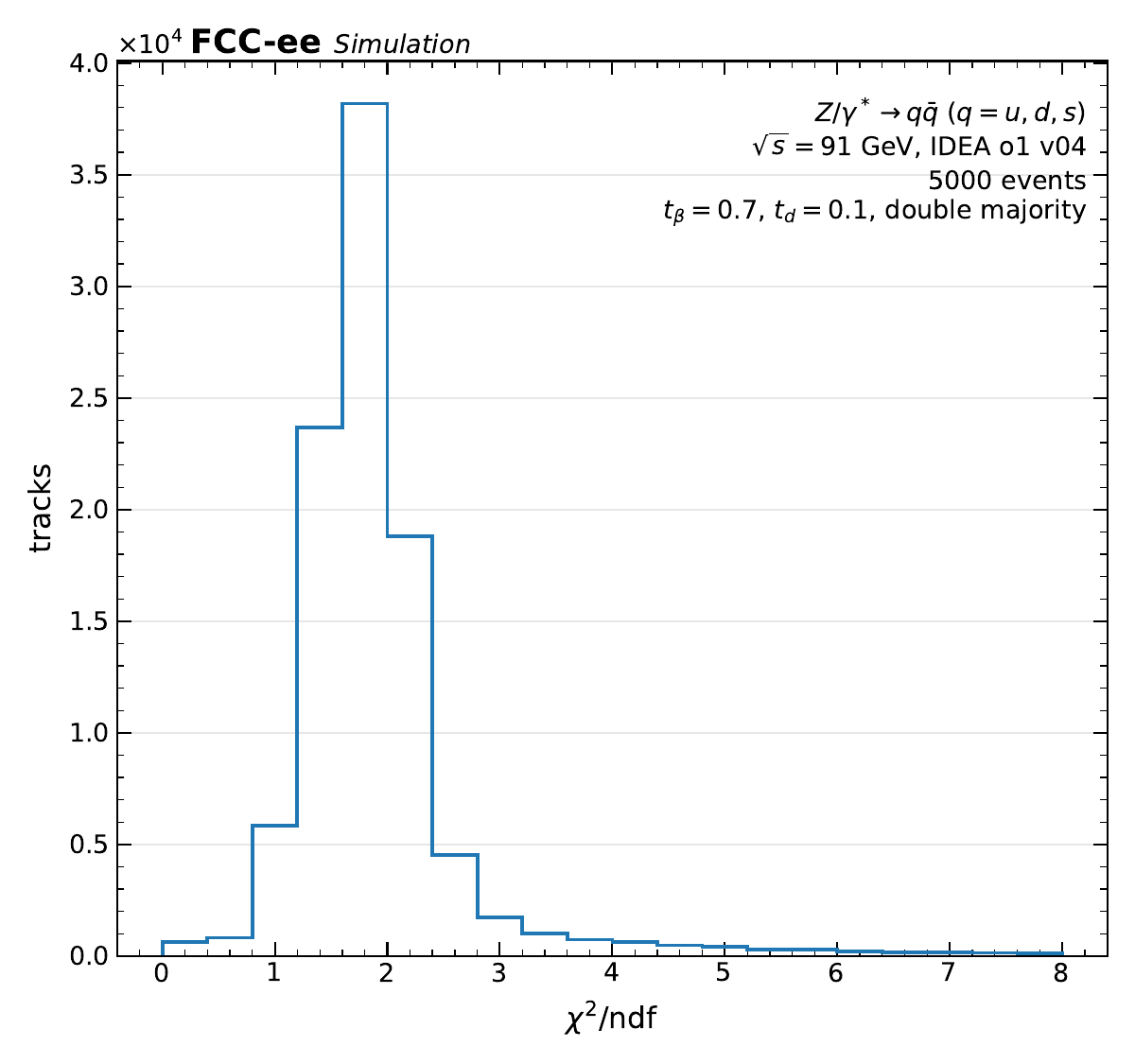}
    \caption{Fit performance. (\textbf{Left}). tracking efficiency as a function of $p_\mathrm{T}$ after pattern recognition and after pattern recognition followed by the GENFIT2 fit (pion hypothesis), for $10^{\circ}<\theta<170^{\circ}$. (\textbf{Right}). distribution of $\chi^2/\mathrm{ndf}$ for the fitted tracks.}
    \label{fig:fit_performance}
\end{figure}

Figure~\ref{fig:fit_performance} summarises the performance of the track fit in terms of reconstruction efficiency and fit quality. The left panel compares the efficiency after pattern recognition with that obtained after the subsequent fit, where a particle is counted as reconstructed only if its matched track is successfully fitted. For $p_\mathrm{T}>0.7$~GeV, the two curves coincide, indicating that the fit converges for essentially all found tracks. Between 0.2 and 0.6~GeV, the additional efficiency loss remains below one percentage point. Larger losses occur in the lowest-$p_\mathrm{T}$ bins, where the efficiency decreases from $\sim$97\% to $\sim$91\% at $p_\mathrm{T}\approx 0.11$~GeV, and from $\sim$96\% to $\sim$93--94\% up to 0.17~GeV.

The right panel shows the $\chi^2/\mathrm{ndf}$ distribution of the fitted tracks. Approximately 80\% of tracks fall between 1.2 and 2.4, with a small tail extending to $\chi^2/\mathrm{ndf}\approx 8$. The peak lies around 1.6--2.0 rather than at unity, suggesting that the hit uncertainties used in the fit are somewhat underestimated. This behavior is partly related to the \gls{daf}, which assigns weights to individual hits that enter the $\chi^2$ calculation. Drift-chamber hits appear to contribute significantly to this effect, as excluding them from the fit results in lower $\chi^2/\mathrm{ndf}$ values.

\subsubsection{Track Parameter Resolution}\label{subsubsec:resolution}

The resolution on each track parameter is obtained from the distribution of the difference between the fitted and the true value, in bins of the true $p_\mathrm{T}$. Each distribution is fitted with the sum of two Gaussians, and the width $\sigma_1$ of the narrower (core) Gaussian is quoted as the resolution.

\begin{figure}[htbp]
    \centering
    \includegraphics[
        width=\textwidth,
    ]{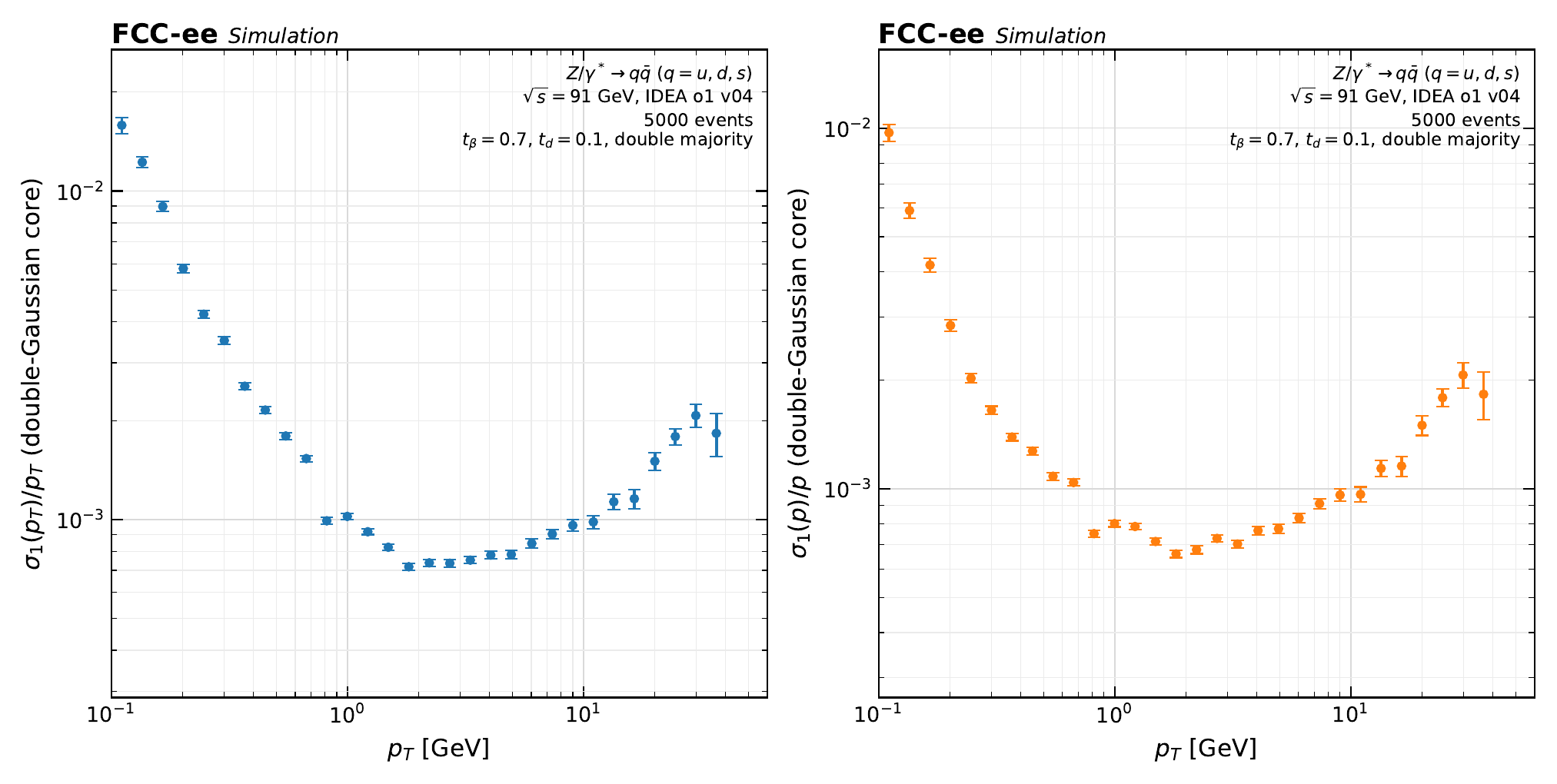}
    \caption{Core resolution $\sigma_1$ (narrow Gaussian of a double-Gaussian fit) as a function of $p_\mathrm{T}$.
    (\textbf{Left}). Relative transverse-momentum resolution $\sigma_1(p_\mathrm{T})/p_\mathrm{T}$.
    (\textbf{Right}). Relative momentum resolution $\sigma_1(p)/p$.}
    \label{fig:pt_res}
\end{figure}

Figure~\ref{fig:pt_res} shows the relative transverse-momentum resolution, $\sigma_1(p_\mathrm{T})/p_\mathrm{T}$, and the relative momentum resolution, $\sigma_1(p)/p$. At low momenta, the resolution deviates from the behavior expected from the Gluckstern parametrisation, whose assumptions are no longer fully applicable in this regime. In particular, particles become increasingly non-relativistic and their shorter trajectories result in a reduced tracking lever arm. Below $p_\mathrm{T}\approx 0.7$~GeV, particles no longer reach the silicon wrapper layer, further reducing the lever arm available for the fit. This effect becomes increasingly pronounced at lower momenta, where particles traverse fewer detector layers and may undergo multiple turns within the drift chamber.
$\sigma_1(p_\mathrm{T})/p_\mathrm{T}$ decreases from $\sim 1.6\%$ at $p_\mathrm{T}\approx 0.11$~GeV to $\sim 10^{-3}$ at 0.8~GeV, and reaches a minimum of $\sim 7\times10^{-4}$ around $p_\mathrm{T}\approx 2$~GeV. At higher momenta the contribution from the intrinsic hit resolution takes over and the resolution degrades again, to $\sim 2\times10^{-3}$ at $p_\mathrm{T}\approx 30$~GeV. This increase is slower than linear in $p_\mathrm{T}$, as expected from the quadrature sum of a constant multiple-scattering term and a term proportional to $p_\mathrm{T}$. The momentum resolution $\sigma_1(p)/p$ shows the same behaviour, from $\sim 1\%$ at 0.11~GeV to a minimum of $\sim 6.5\times10^{-4}$ around 2~GeV and $\sim 2\times10^{-3}$ at 30~GeV.

\begin{figure}[htbp]
    \centering
    \includegraphics[
        width=\textwidth,
    ]{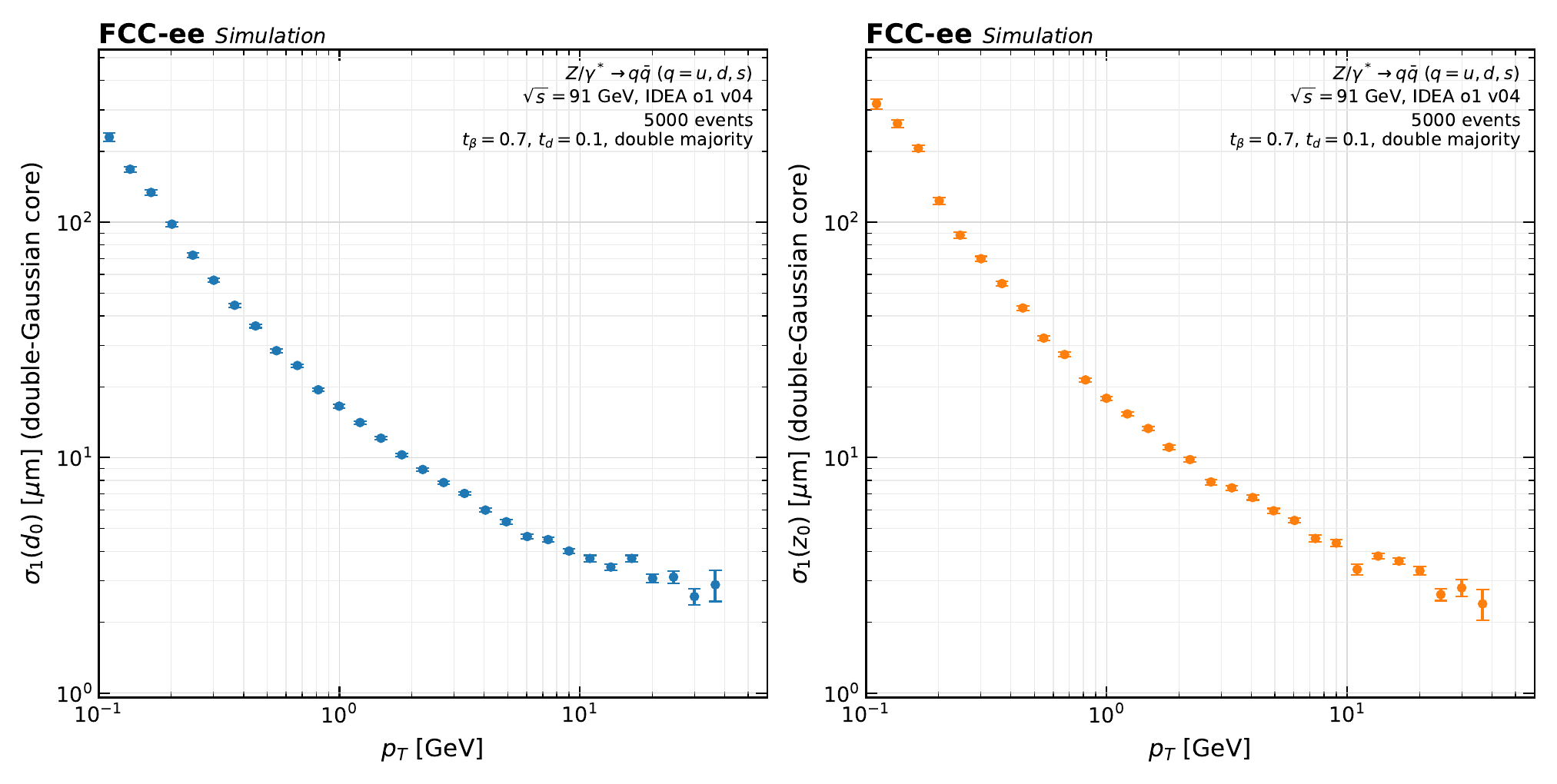}
    \caption{Core resolution $\sigma_1$ (narrow Gaussian of a double-Gaussian fit) of the impact parameters as a function of $p_\mathrm{T}$.
    (\textbf{Left}). Transverse impact parameter $d_0$.
    (\textbf{Right}). Longitudinal impact parameter $z_0$.}
    \label{fig:ip_res}
\end{figure}

Figure~\ref{fig:ip_res} shows the transverse and longitudinal impact-parameter resolutions, $\sigma_1(d_0)$ and $\sigma_1(z_0)$. Both decrease steadily with $p_\mathrm{T}$, as the multiple-scattering contribution falls off: $\sigma_1(d_0)$ goes from $\sim 230~\mu$m at 0.11~GeV to $\sim 17~\mu$m at 1~GeV and $\sim 4~\mu$m at 10~GeV, and $\sigma_1(z_0)$ from $\sim 320~\mu$m to $\sim 18~\mu$m and $\sim 4~\mu$m over the same range. Above $\sim 20$~GeV both flatten out at about 2.5--3~$\mu$m, where the resolution is limited by the intrinsic resolution of the vertex detector.

\subsubsection{Computational Performance}\label{subsubsec:timingFitter}

\begin{figure}[htbp]
    \centering
    \includegraphics[
        width=1\textwidth,
    ]{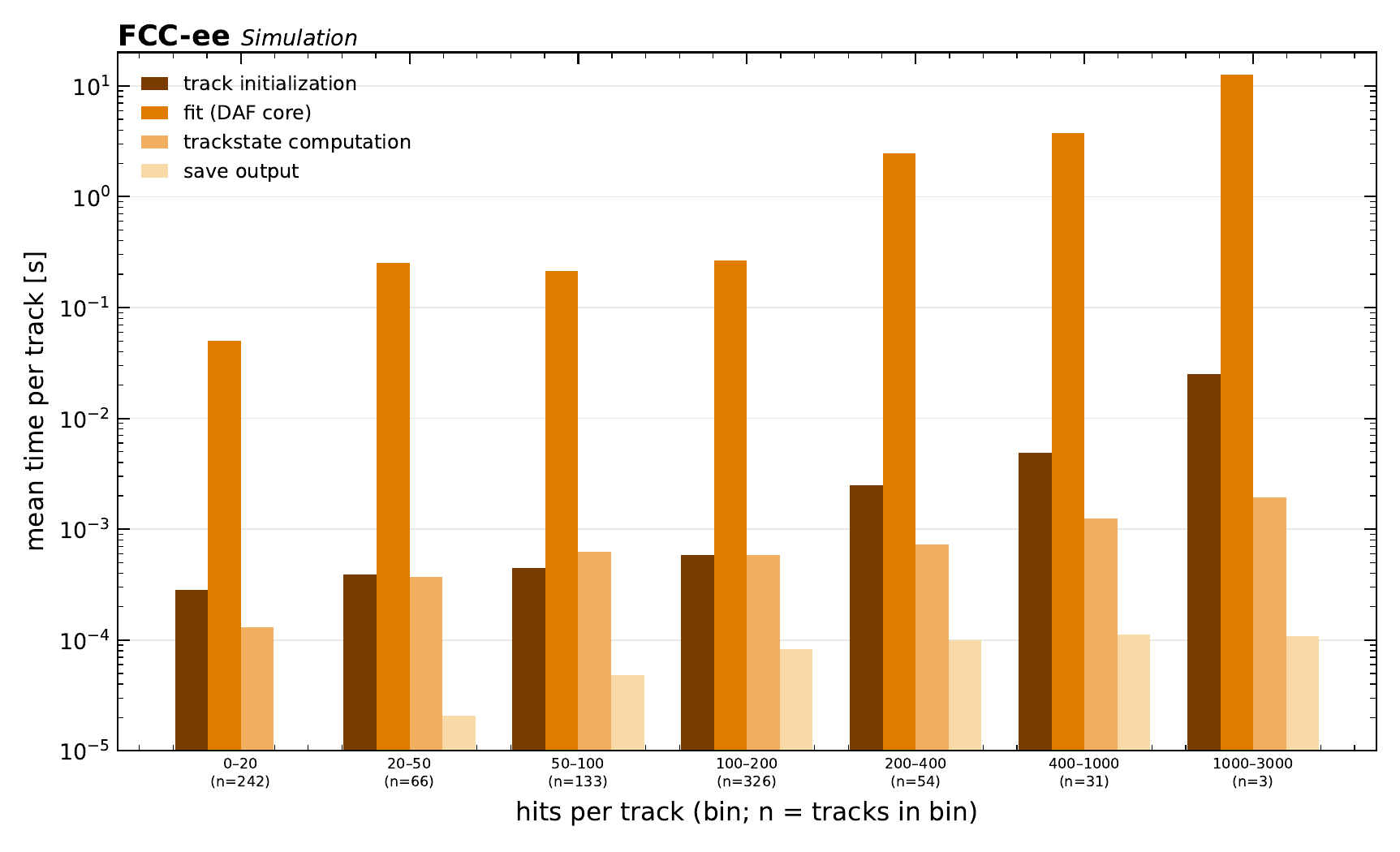}
    \caption{Mean time per track of each phase of the track fit (track initialization, \gls{daf} fit, track-state computation, output saving) in bins of the number of hits per track; $n$ is the number of tracks in each bin. The vertical axis is logarithmic.}
    \label{fig:timing_fit}
\end{figure}

Figure~\ref{fig:timing_fit} shows the mean time per track of each phase of the fit (track initialization, \gls{daf} fit, computation of the track states and output saving), in bins of the number of hits on the track, for a total of 855 fitted tracks. The \gls{daf} fit dominates the cost in every bin. It takes $\sim 0.05$~s for tracks with fewer than 20 hits and $\sim 0.2$--0.3~s for tracks with 20--200 hits, which make up most of the sample. For tracks with more than 200 hits, which are mostly low-$p_\mathrm{T}$ particles looping in the drift chamber, the fit time increases sharply, to $\sim 2.5$~s for 200--400 hits, $\sim 4$~s for 400--1000 hits and $\sim 13$~s for the three tracks with more than 1000 hits. Although these tracks are only about 10\% of the sample, they account for roughly two thirds of the total fit time. The other phases are between one and three orders of magnitude cheaper than the \gls{daf} fit ($\sim 2\times10^{-5}$--$2.5\times10^{-2}$~s).

\subsection{Detector Agnosticity}\label{subsec:agnostic}

A key feature of the proposed reconstruction chain is that neither \gls{ggtf} nor GENFIT2 relies on assumptions specific to a given detector geometry or tracking technology. \gls{ggtf} operates directly on the set of hits in an event, learning a latent-space embedding in which hits from the same particle are clustered together, without requiring predefined seeds, layer ordering or detector-specific road definitions. Similarly, GENFIT2 provides a generic interface to different measurement types and detector geometries. To demonstrate this flexibility, the reconstruction chain has also been applied to the CLD detector concept.

CLD and IDEA follow fundamentally different tracking designs. In IDEA, a silicon vertex detector is followed by a large-volume, low-mass drift chamber, which provides a large number of measurements per track, and an outer silicon wrapper. CLD instead relies on a full silicon tracking system, in which the vertex detector is surrounded by inner and outer silicon trackers. As a result, tracks in CLD are reconstructed from a small number of high-precision space points rather than from a long sequence of drift-chamber measurements. This yields a considerably sparser hit pattern and a different material distribution along the trajectory. Both detectors operate in a 2~T solenoidal field.

\begin{figure}[htbp]
    \centering
    \includegraphics[width=0.49\textwidth]{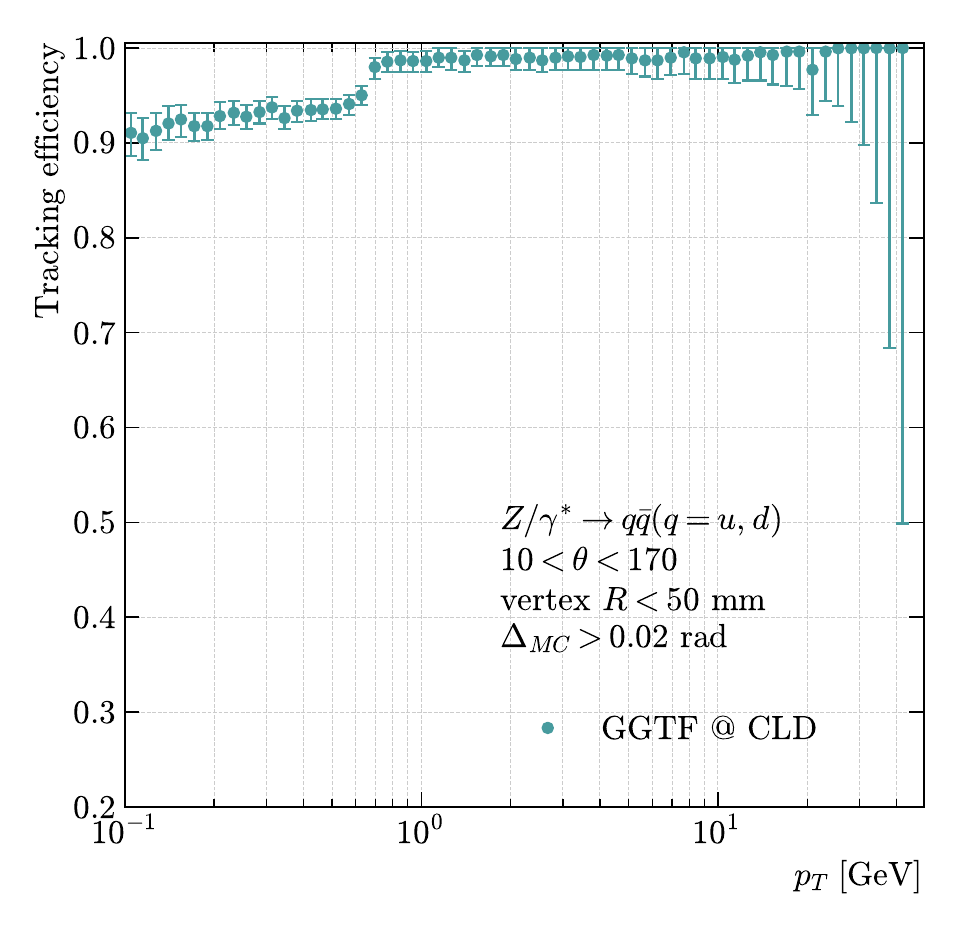}
    \hfill
    \raisebox{0.7cm}{\includegraphics[width=0.49\textwidth]{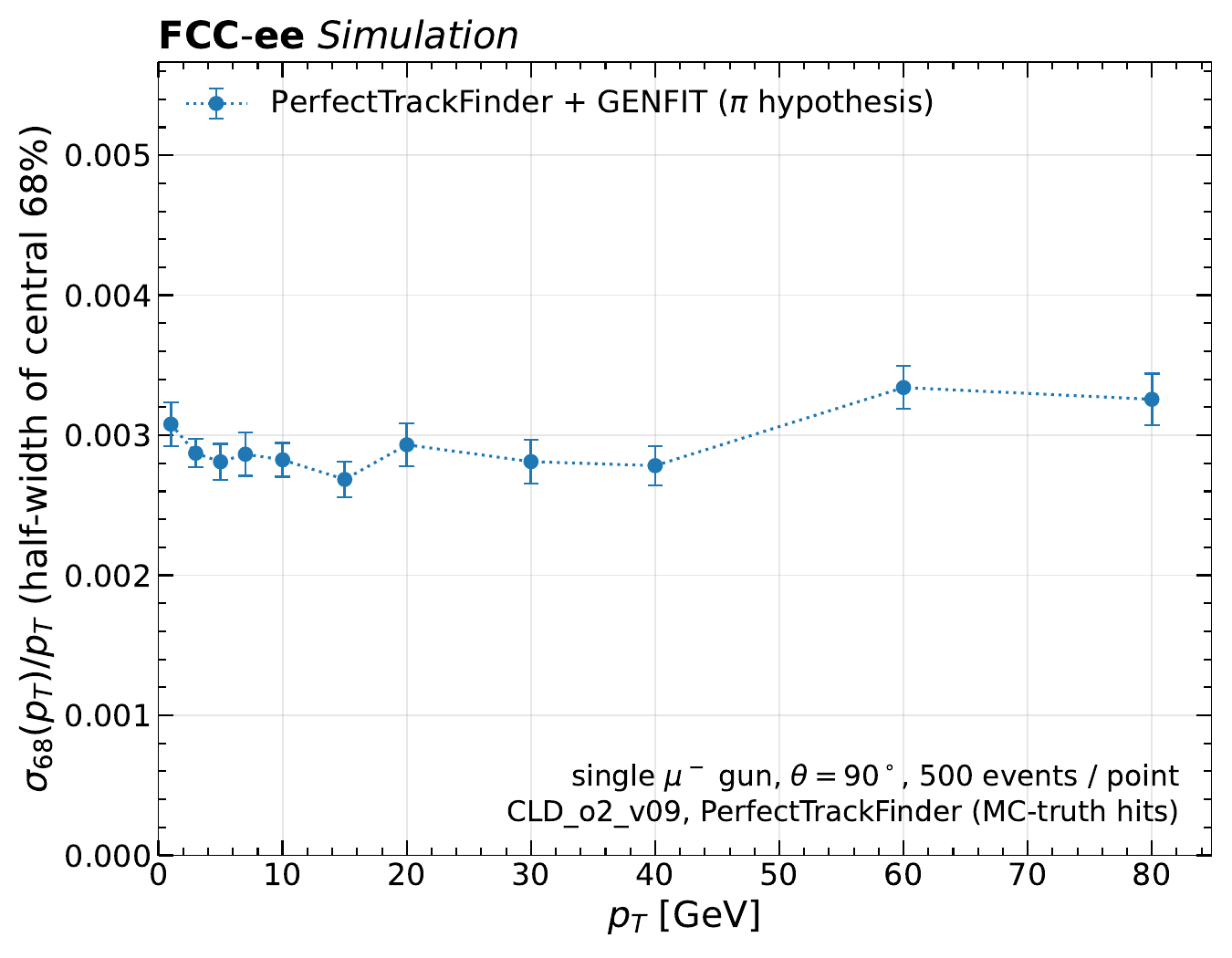}}
    \caption{Reconstruction performance in the CLD detector.
    (\textbf{Left}). \gls{ggtf} tracking efficiency as a function of $p_\mathrm{T}$ for $Z/\gamma^{*}\to q\bar{q}$ ($q=u,d$) events, for particles with $10^{\circ}<\theta<170^{\circ}$, production vertex $R<50$~mm and angular separation $\Delta_\mathrm{MC}>0.02$~rad; adapted from Ref.~\cite{GGTF_CHEP2024}.
    (\textbf{Right}). Relative transverse-momentum resolution $\sigma_{68}(p_\mathrm{T})/p_\mathrm{T}$ (half-width of the central 68\% interval) as a function of $p_\mathrm{T}$ for single $\mu^-$ events at $\theta=90^{\circ}$ (500 events per point), obtained with Monte Carlo truth track finding followed by the GENFIT2 fit (pion hypothesis).}
    \label{fig:cld}
\end{figure}

Figure~\ref{fig:cld} (left), adapted from Ref.~\cite{GGTF_CHEP2024} where the study of \gls{ggtf} on CLD was first presented, shows the \gls{ggtf} tracking efficiency in CLD as a function of $p_\mathrm{T}$ for $Z/\gamma^{*}\to q\bar{q}$ ($q=u,d$) events, for particles with $10^{\circ}<\theta<170^{\circ}$, a production vertex within $R<50$~mm, and an angular separation from other simulated particles $\Delta_\mathrm{MC}>0.02$~rad. The overall behaviour closely mirrors that observed in IDEA. The efficiency is about 91--94\% below $p_\mathrm{T}\simeq 0.7$~GeV and rises sharply to a plateau of $\sim$98--99\% above this value, which extends up to the highest momenta, where the statistical uncertainties become large. As in IDEA, the step around 0.7~GeV is associated with low-momentum particles that do not reach the outermost tracking layers and curl inside the tracker volume. These particles leave fewer measurements, or overlapping hits from multiple turns, which are more difficult to cluster. The fact that the same network architecture achieves comparable performance on a sparse, all-silicon hit pattern shows that \gls{ggtf} adapts to the detector layout rather than depending on the dense measurements provided by a drift chamber.

The track fit was validated independently of the pattern recognition using single $\mu^-$ events generated at $\theta=90^{\circ}$, with 500 events per momentum point. In these events the hits were assigned to tracks using Monte Carlo truth information (perfect track finding) and then fitted with GENFIT2 under the pion hypothesis. Figure~\ref{fig:cld} (right) shows the resulting relative transverse-momentum resolution, quantified as the half-width of the central 68\% interval of the residual distribution, $\sigma_{68}(p_\mathrm{T})/p_\mathrm{T}$. The resolution is approximately constant at $\sim(2.7$--$3.1)\times10^{-3}$ between 1 and 40~GeV and increases slightly to $\sim 3.3\times10^{-3}$ at 60--80~GeV. This indicates that the multiple-scattering contribution dominates over most of the momentum range, with the intrinsic hit-resolution term starting to emerge only at the highest momenta. GENFIT2 therefore provides stable and well-behaved fits for silicon-only measurements, without detector-specific modifications to the fitting procedure.

These results demonstrate that both components of the reconstruction chain can be deployed on detector concepts with very different tracking technologies. This makes the approach a suitable common tool for comparative studies of \gls{fcc}-ee detector designs.

\section{Conclusions}\label{sec:conclusions}

We have presented a detector-agnostic tracking chain for the IDEA detector at \gls{fcc}-ee, combining the \gls{ggtf} graph-neural-network track finder with a GENFIT2-based track fit. The chain is implemented as Gaudi algorithms within the Key4hep framework and evaluated on $Z/\gamma^{*}\to q\bar{q}$ ($q=u,d,s$) events at $\sqrt{s}=91$~GeV. \gls{ggtf} reconstructs more than 95\% of the reconstructable particles over almost three orders of magnitude in $p_\mathrm{T}$, reaching 98--99\% above 0.7~GeV. The remaining inefficiency is concentrated among low-momentum particles at central polar angles, which undergo multiple turns in the drift chamber and produce overlapping hits that are challenging to cluster. The fake rate remains at the per-mille level for $p_\mathrm{T}>0.2$~GeV, increasing to approximately 1--2\% at lower momenta. The subsequent fit preserves the reconstruction efficiency above 0.7~GeV, with only limited additional losses at lower momenta. The fitted tracks achieve a relative transverse-momentum resolution of approximately $7\times10^{-4}$ around \SI{2}{GeV} and impact-parameter resolutions of about 3~$\mu$m at high momentum. At low momentum, the momentum resolution deteriorates due to multiple scattering and the reduced tracking lever arm, as particles no longer reach the outer silicon wrapper. On CPU, track finding takes 0.2--5~s per event, with the \gls{gnn} inference accounting for nearly all the computational cost and clustering introducing negligible overhead. The fitting time is dominated by the \gls{daf} processing of long, looping tracks, making its optimisation a priority for future developments. These results demonstrate the potential of combining geometric deep learning and conventional track fitting for detector-agnostic reconstruction in gaseous tracking systems.

\printglossary[type=\acronymtype, title={Glossary}, style=long3col]

\bibliography{sn-bibliography}

\end{document}